%% file: 00_Main.tex
\documentclass[conference]{IEEEtran}
\IEEEoverridecommandlockouts
\usepackage{multirow}
\usepackage{amsmath,amssymb,amsfonts}
\usepackage{graphicx}
\usepackage{textcomp}
\usepackage{pifont}
\DeclareUnicodeCharacter{2460}{\ding{172}}
\DeclareUnicodeCharacter{2461}{\ding{173}}
\DeclareUnicodeCharacter{2462}{\ding{174}}
\usepackage{xcolor}
\usepackage[ruled,vlined,shortend,linesnumbered]{algorithm2e}
\usepackage[numbers,sort&compress]{natbib}
\usepackage{xcolor}
\usepackage{makecell}
\usepackage{adjustbox}
\usepackage{url}
\def\BibTeX{{\rm B\kern-.05em{\sc i\kern-.025em b}\kern-.08em
    T\kern-.1667em\lower.7ex\hbox{E}\kern-.125emX}}

\newenvironment{compactpoints}{%
  \setlength{\parskip}{0pt}%
  \begin{list}{\arabic{enumi})}{%
    \usecounter{enumi}%
    \setlength{\leftmargin}{1.1em}%
    \setlength{\labelwidth}{0.85em}%
    \setlength{\labelsep}{0.25em}%
    \setlength{\topsep}{0pt}%
    \setlength{\partopsep}{0pt}%
    \setlength{\itemsep}{0pt}%
    \setlength{\parsep}{0pt}%
    \setlength{\itemindent}{0pt}%
    \setlength{\listparindent}{0pt}%
  }%
}{\end{list}}

\begin{document}

\title{BLoCS-GDN: Block-Level Streaming and Cooperative Scheduling for Efficient Gated DeltaNet}

\author{%
\IEEEauthorblockN{%
Jiayi Wang\textsuperscript{1}, Minghan Jiang\textsuperscript{1},
Chenyu Ni\textsuperscript{1}, Yuqi Jiang\textsuperscript{2},
Weixin Zhou\textsuperscript{2},\\
Xiaodong Liu\textsuperscript{2}, Weihong Xu\textsuperscript{1},
Cheng Zhuo\textsuperscript{1}, and Xunzhao Yin\textsuperscript{1}}
\IEEEauthorblockA{%
\textsuperscript{1}Zhejiang University, Hangzhou, China\\
\textsuperscript{2}Vivo Mobile Communication (Shenzhen) Co., Ltd., Shenzhen, China}
}

\maketitle

\begin{abstract}
As large language models (LLMs) advance toward long-context applications and edge inference, linear attention reduces the computational and KV-cache overheads of full attention through linear complexity and fixed-size recurrent states. Delta Rule-based linear attention, exemplified by Gated DeltaNet (GDN), has become an important component of leading LLMs, accounting for a substantial fraction of attention layers and motivating efficient acceleration. 
However, despite its linear complexity, GDN updates its recurrent state at each token, introducing sequential dependencies that hinder parallel execution.
Although chunkwise algorithms and existing GPU/NPU optimizations improve GDN parallelism, local dependencies within intra-chunk precomputation and sequential constraints on inter-chunk state propagation still introduce execution stalls and underutilized hardware resources, particularly on resource-constrained edge devices.
To address these challenges, we present BLoCS-GDN, an efficient ASIC accelerator for GDN and its variants.
It combines block-granular streaming to enable cross-stage pipelining and cross-chunk computation overlap, cooperative multi-group execution to mitigate workload imbalance, and DFG-guided offline scheduling to optimize task execution. Compared with a leading GPU implementation, BLoCS-GDN achieves up to 4.33$\times$ core speedup, 18.59$\times$ energy-delay product (EDP) improvement, and 1.80$\times$ model-level speedup across GDN, KDA, and GDN2.
\end{abstract}


\input{01_Introduction}
\input{02_Background}

\input{03_Proposed_Design}

\input{04_Evaluation}

\input{05_Conclusion}

\footnotesize
{
\bibliographystyle{IEEEqy}
\bibliography{bib}
}


\end{document}

%% file: 01_Introduction.tex
\section{Introduction}
\label{sec:intro}

As LLMs increasingly target long-context applications and edge deployment, efficient inference under constrained compute, memory, and power budgets becomes increasingly important~\cite{llm_flash}. Full attention incurs quadratic computational complexity during prefill and requires KV cache growing with context length~\cite{attention,paged_attention}. Linear attention instead compresses historical information into a fixed-size recurrent state, reducing computational and storage overheads for long-sequence processing~\cite{linear_attention,fast_weights}. 
Delta Rule-based Gated DeltaNet (GDN) and its variants have become prominent linear-attention mechanisms, accounting for the majority of attention layers in recent LLMs such as Qwen3.5 and Kimi Linear~\cite{gdn,qwen35,kimi_linear}. Their prevalence makes efficient GDN execution increasingly important for edge inference.

\begin{figure}[!t]
  \centering
  \includegraphics[width=\columnwidth]{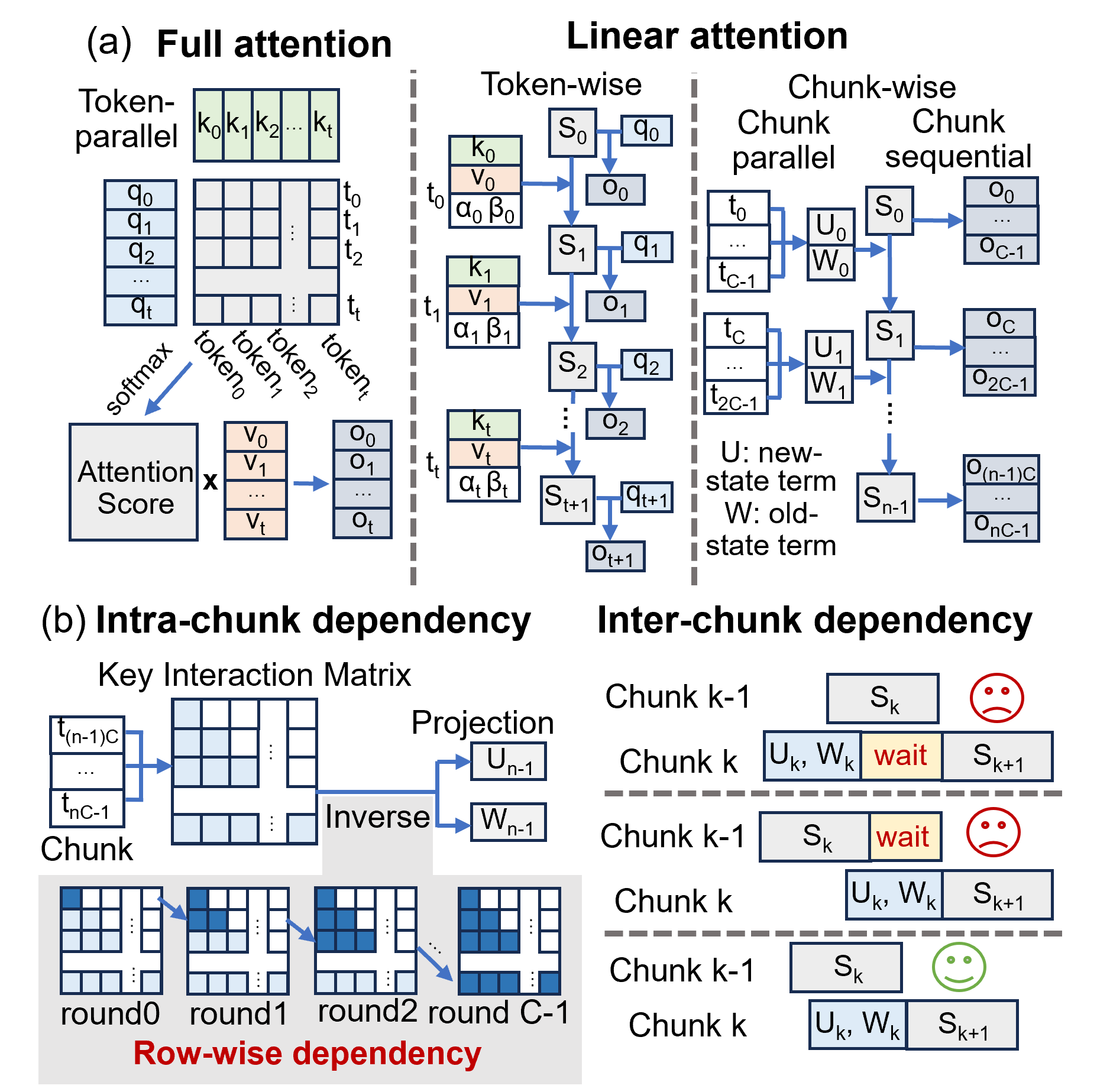}
  \vspace{-4ex}
  \caption{Parallelism and dependencies in GDN prefill. (a) Full attention versus token-wise and chunkwise linear attention. (b) Row-wise dependency in intra-chunk inversion and inter-chunk stalls caused by misaligned precomputation and incoming state.}
  \label{fig:overview}
\vspace{-3ex}
\end{figure}

However, lower algorithmic complexity does not guarantee efficient hardware execution~\cite{data_movement}. As shown in Fig.~\ref{fig:overview}(a), full attention exploits regular, token-parallel matrix operations, whereas GDN's token-wise recurrence introduces sequential state dependencies. Chunkwise algorithms recover partial parallelism by separating state-independent precomputation from sequential state updates across chunks~\cite{deltanet}. Nevertheless, as illustrated in Fig.~\ref{fig:overview}(b), lower-triangular inversion in precomputation retains inter-row dependencies, while each chunk's state update must await both its precomputed results and the preceding state. Consequently, task dependencies and execution timing limit computation overlap and can leave compute resources underutilized, constraining GDN performance beyond raw compute throughput.

Prior GPU optimizations, including FLA, MXR, and FlashQLA, improve GDN execution through triangular inversion optimization and operator fusion~\cite{fla,mxr,flashqla}. However, synchronization between precomputation and state recurrence still limits fine-grained computation overlap, while their execution strategies are not tailored to the resource constraints of edge devices. HA-NPU improves state locality through head-centric mapping for edge NPUs, but its chunk-sequential execution limits inter-chunk overlap~\cite{hanpu}. Dedicated ASICs offer greater flexibility to jointly optimize computation overlap and state locality through customized dataflow and resource organization. Realizing this potential under constrained hardware budgets presents three key challenges:

\begin{compactpoints}
\item \textbf{Compute Granularity and Execution Overheads.}
    Row-dependent intra-chunk inversion and matrix-intensive inter-chunk state updates favor different execution granularities, creating a trade-off between array utilization and buffering and synchronization overheads.

\item \textbf{Parallel Mapping and State Locality.}
    Head-level state residency reduces data movement but limits independent cross-chunk parallelism. 
    Increasing chunk concurrency may incur additional state-transfer overhead and require more compute resources.

\item \textbf{Task Timing and Resource Contention.}
    Dependency-ready tasks may compete for shared resources. Issuing them without coordination can delay latency-critical computations and miss opportunities for operand reuse.

\end{compactpoints}

To address these challenges, we propose BLoCS-GDN, a resource-efficient ASIC accelerator for edge GDN, with three complementary mechanisms:

\begin{compactpoints}
\item \textbf{Block-Granular Streaming Dataflow.}
    A dependency-driven producer–consumer pipeline streams intermediate results from blockwise inversion to downstream computations. This enables cross-stage pipelining and cross-chunk overlap between independent precomputation and sequential state updates, reducing execution stalls.

\item \textbf{Cooperative Multi-Group Architecture.}
    A cooperative architecture maintains centralized per-head state management and assigns each chunk to a single owner group, enabling parallel precomputation and local data reuse. Groups are allowed to assist each other with available compute resources, mitigating workload imbalance without recurrent-state migration.

\item \textbf{DFG-Guided Offline Scheduling.}
    A resource-aware offline scheduling framework represents GDN and its variants as dataflow graphs (DFGs), jointly optimizing task ordering, resource allocation, data sharing, and issue timing based on critical-path priorities and hardware constraints, with lightweight runtime control for task issuance.

\end{compactpoints}

We implement BLoCS-GDN in SystemVerilog and evaluate it using 7-nm technology. 
Compared with a leading GPU implementation, BLoCS-GDN achieves up to 4.33$\times$ core speedup and 18.59$\times$ EDP improvement across GDN, KDA, and GDN2, along with up to 1.80$\times$ model-level speedup.

%% file: 02_Background.tex
\section{Background and Motivation}
\label{sec:background}

\subsection{Gated DeltaNet and Chunkwise Computation}

Gated DeltaNet (GDN)~\cite{gdn} compresses historical information into a fixed-size recurrent state $\mathbf{S}_t \in \mathbb{R}^{d_k \times d_v}$, updated for each token $t$ as
\begin{equation}
\left\{
\begin{aligned}
\mathbf{S}_t &=
\alpha_t(\mathbf{I}-\beta_t\mathbf{k}_t\mathbf{k}_t^\top)
\mathbf{S}_{t-1}
+\beta_t\mathbf{k}_t\mathbf{v}_t^\top,\\
\mathbf{o}_t &= \mathbf{q}_t^\top\mathbf{S}_t,
\end{aligned}
\right.
\label{eq:gdn_recurrence}
\end{equation}
where $\mathbf{q}_t$, $\mathbf{k}_t$, and $\mathbf{v}_t$ are the query, key, and value vectors, and $\alpha_t$ and $\beta_t$ control state decay and memory updates. The recurrent dependency imposes sequential token-wise execution. Kimi Delta Attention (KDA) extends GDN with key-channel-wise decay while retaining scalar $\beta_t$, whereas GDN2 further introduces independent vector erase $\mathbf{b}_t\in\mathbb{R}^{d_k}$ and write $\mathbf{w}_t\in\mathbb{R}^{d_v}$ gates~\cite{kimi_linear,gdn2}.

To expose prefill parallelism, chunkwise GDN partitions the sequence into $C$-token chunks and reformulates the recurrence using triangular inversion and matrix multiplications~\cite{deltanet,gdn}. For chunk inputs $\mathbf{Q}$, $\mathbf{K}$, and $\mathbf{V}$, define $\gamma_i=\prod_{j=1}^{i}\alpha_j$, $\boldsymbol{\Lambda}=\operatorname{diag}(\gamma_1,\ldots,\gamma_C)$, and $\rho=\gamma_C$. The chunk-local precomputations are
\begin{equation}
\left\{
\begin{aligned}
&\mathbf{T}=\mathbf{L}^{-1} = \bigl[\mathbf{I}+\operatorname{tril}_{-1}\bigl(
\operatorname{diag}(\boldsymbol{\beta})
\boldsymbol{\Lambda}\mathbf{K}\mathbf{K}^\top
\boldsymbol{\Lambda}^{-1}\bigr)\bigr]^{-1},\\
&\bigl[\mathbf{U}\;\mathbf{W}\bigr] =
\mathbf{T}\operatorname{diag}(\boldsymbol{\beta})
\bigl[\mathbf{V}\;\boldsymbol{\Lambda}\mathbf{K}\bigr],
\end{aligned}
\right.
\label{eq:gdn_chunk_local}
\end{equation}
where $\operatorname{tril}_{-1}(\cdot)$ extracts the strictly lower-triangular part and $[\cdot\;\cdot]$ denotes horizontal concatenation. $\mathbf{L}$ captures intra-chunk key interactions, while $\mathbf{U}$ and $\mathbf{W}$ encode state-independent new-memory contribution and old-state correction terms, respectively.

Given the incoming state $\mathbf{S}_{\mathrm{in}}$, the memory correction, state update, and output are computed as
\begin{equation}
\left\{
\begin{aligned}
&\boldsymbol{\Delta} =
\mathbf{U}-\mathbf{W}\mathbf{S}_{\mathrm{in}},\\
&\mathbf{S}_{\mathrm{out}} =
\rho\left(\mathbf{S}_{\mathrm{in}}+
\mathbf{K}^\top\boldsymbol{\Lambda}^{-1}
\boldsymbol{\Delta}\right),\\
&\mathbf{O} =
\boldsymbol{\Lambda}\mathbf{Q}\mathbf{S}_{\mathrm{in}}+
\boldsymbol{\Lambda}\operatorname{tril}
(\mathbf{Q}\mathbf{K}^\top)
\boldsymbol{\Lambda}^{-1}\boldsymbol{\Delta},
\end{aligned}
\right.
\label{eq:gdn_chunk_update}
\end{equation}
where $\operatorname{tril}(\cdot)$ includes the diagonal and $\mathbf{S}_{\mathrm{out}}$ feeds the next chunk. Thus, chunk-local precomputation can proceed independently across chunks, whereas state propagation remains sequential.

\subsection{Related Work and Motivation}

Existing studies improve GDN efficiency through algorithmic parallelization and hardware-aware optimization, yet high-throughput and resource-constrained edge settings retain distinct execution bottlenecks.

For \textbf{high-throughput execution}, FLA~\cite{fla} separates chunk-local precomputation, state recurrence, and output generation into GPU kernels, exploiting cross-chunk parallelism but delaying state updates until all chunks complete precomputation. MXR~\cite{mxr} combines small-block inversion with matrix-multiplication-based recursive assembly to improve triangular inversion efficiency and stability. To achieve full-layer speedup, it further fuses surrounding GDN operators into a MegaKernel, reducing intermediate data movement and kernel overhead. FlashQLA~\cite{flashqla} improves GPU execution through algebraic reformulation, selective operator fusion, and warp specialization. Nevertheless, \textbf{phase-level synchronization may delay state updates} even when their precomputed results and incoming states are ready, extending the sequential state-recurrence path and limiting overlap with independent precomputation in other chunks.

For \textbf{resource-constrained edge execution}, HA-NPU~\cite{hanpu} instead employs head-level parallelism and chunk-sequential execution, combining operator fusion, lifetime-aware reordering, and data-layout optimization to preserve state locality and reduce inter-core transfers. However, \textbf{chunk-sequential execution limits inter-chunk parallelism}. These limitations motivate a dedicated ASIC that combines intra-chunk stage pipelining with inter-chunk computation overlap while preserving state locality and coordinating fine-grained task execution and shared-resource allocation under area and power constraints.

%% file: 03_Proposed_Design.tex
\section{PROPOSED ARCHITECTURE}
\label{sec:arch}

\begin{figure}[!t]
  \centering
  \includegraphics[width=\columnwidth]{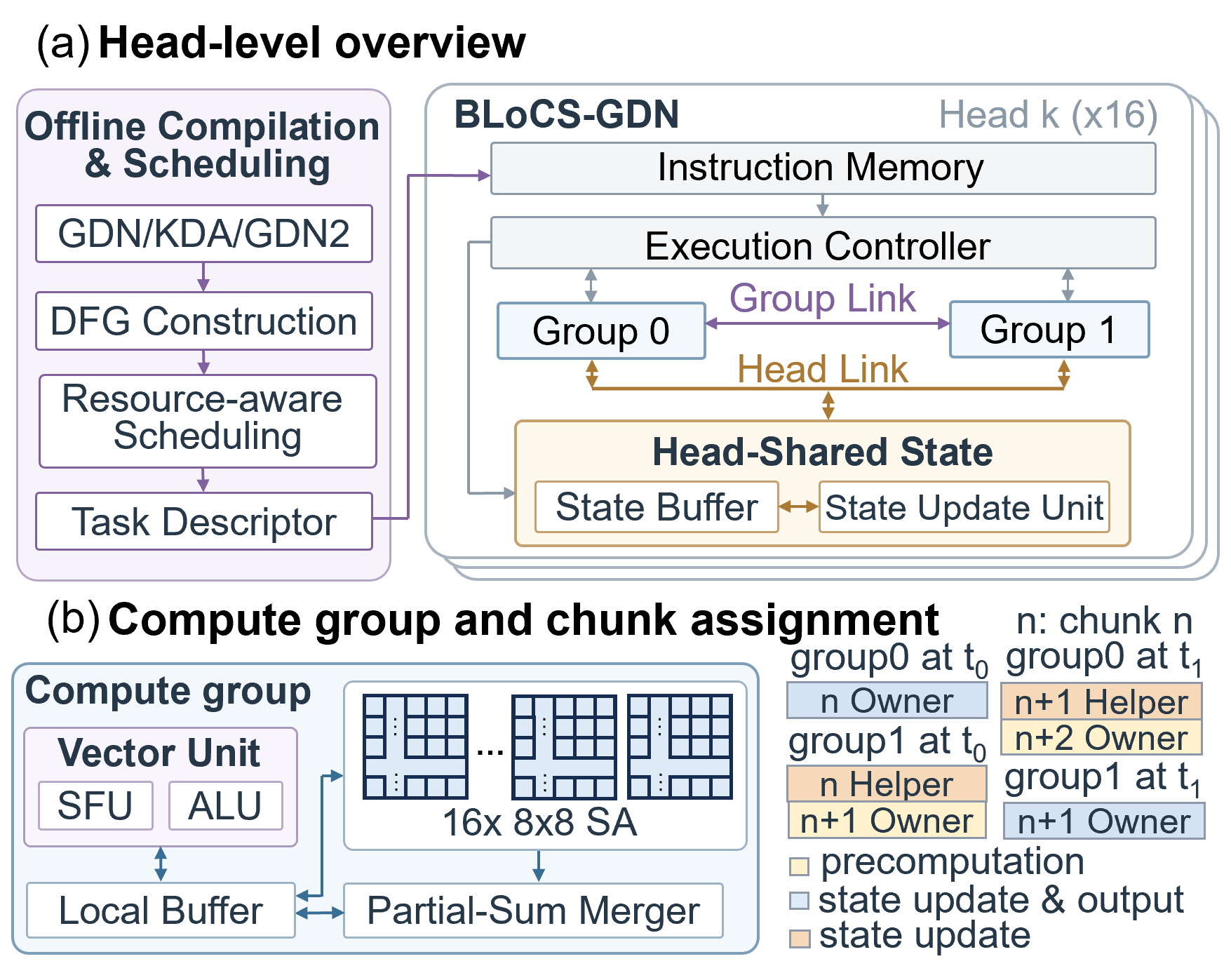}
  \vspace{-5ex}
  \caption{Overall architecture of BLoCS-GDN. Offline DFG-guided scheduling generates task schedules; each head integrates two cooperative groups and a head-shared state unit, with Owner and Helper roles alternating across chunks.}
  \label{fig:architecture}
  \vspace{-3ex}
\end{figure}

Fig.~\ref{fig:architecture} presents the overall architecture of BLoCS-GDN. ① GDN and its variants are decomposed by an offline compiler into block-granular DFG tasks with explicit dependencies and resource requirements, enabling a fine-grained streaming pipeline to reduce dependency-induced stalls. ② Each head integrates two compute groups and a head-shared state unit. Each chunk is assigned to one group as its Owner, while the peer group can assist with state update tasks as a Helper using available SAs, mitigating workload imbalance without state migration. 
③ To better coordinate these tasks, DFG-guided offline scheduling prioritizes latency-critical tasks and plans resource mapping and issue timing, storing task descriptors in instruction memory. Lightweight runtime control checks operand readiness and resource availability before task issuance.

\begin{figure}[!t]
  \centering
  \includegraphics[width=\columnwidth]{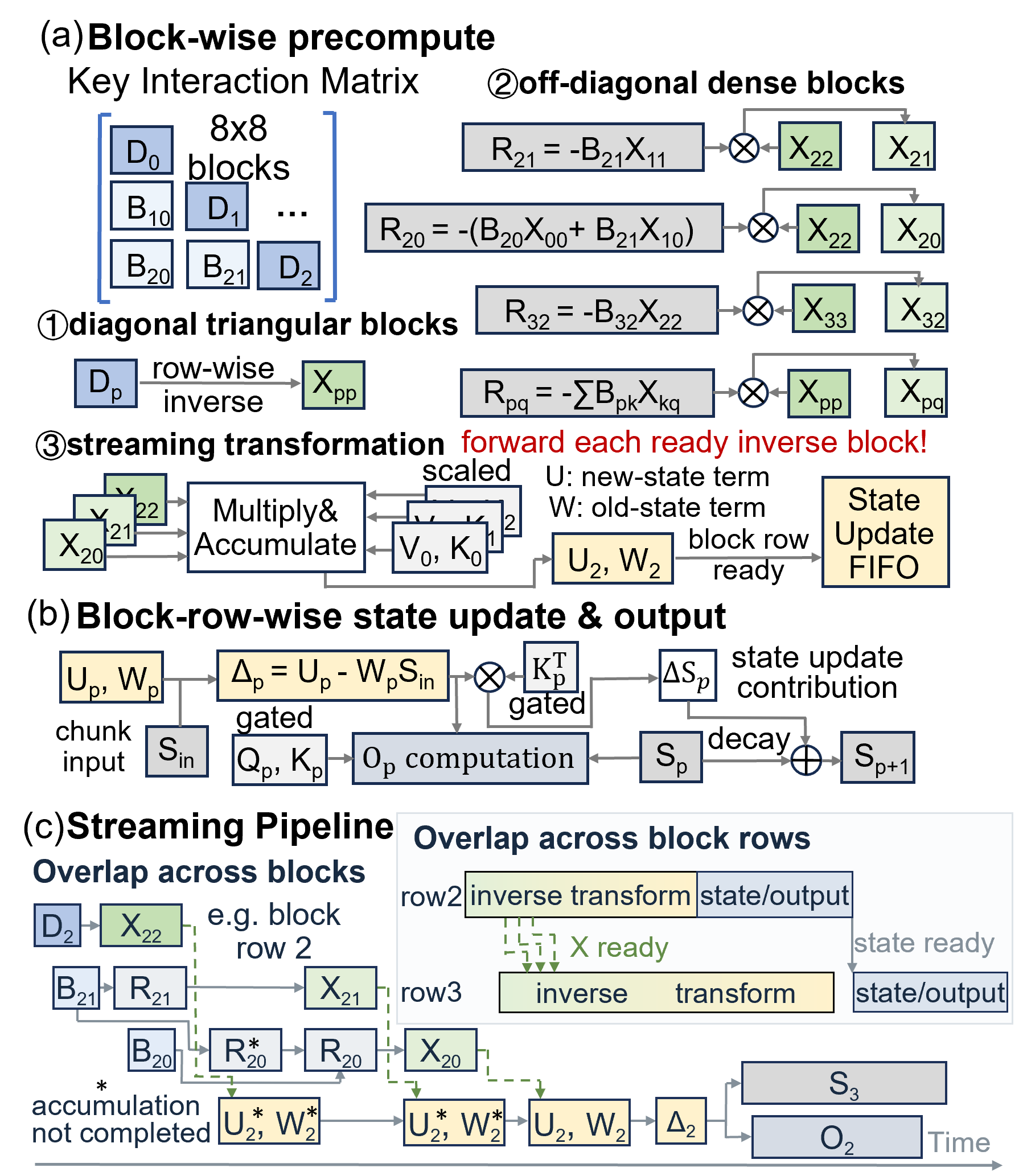}
  \vspace{-5ex}
  \caption{Block-granular streaming dataflow.
(a) Blockwise inversion and update-term generation.
(b) Block-row-wise state update and output computation.
(c) Streaming execution across blocks and block rows, where ready blocks are forwarded to downstream computations immediately.}
  \label{fig:streaming}
  \vspace{-5ex}
\end{figure}

\begin{figure*}[!t]
  \centering
  \includegraphics[width=\textwidth]{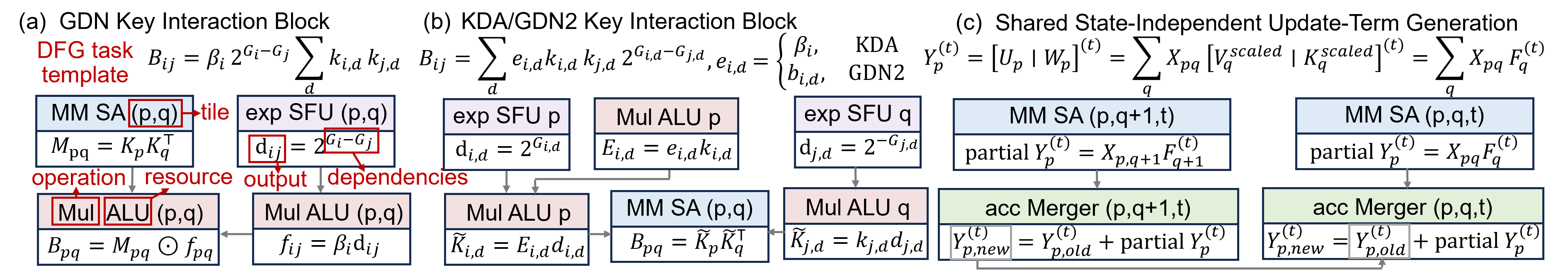}
  \vspace{-5ex}
  \caption{Representative task-level DFGs for GDN variants ($G$: cumulative log-decay). Tasks specify operation, tile, dependencies, resource, and output.}
  \label{fig:dfg}
  \vspace{-4ex}
\end{figure*}

\subsection{Block-Granular Streaming Dataflow}
\label{sec:block_streaming}

Fig.~\ref{fig:streaming}(a) shows how BLoCS-GDN partitions the intra-chunk lower-triangular coefficient matrix into diagonal triangular blocks and off-diagonal dense blocks. The diagonal blocks are independently inverted using row-wise triangular solves, while off-diagonal inverse blocks are constructed through matrix-multiplication-based block recurrences as their prerequisites become available~\cite{mxr}. These computations do not follow a strictly row-serial order. For example, $X_{21}$ and $X_{32}$ have no direct dependency and can execute concurrently once their respective prerequisites are satisfied, exposing block-level parallelism beyond conventional row-wise inversion.

Building on this decomposition, BLoCS-GDN organizes blockwise inversion and state-independent update-term generation into a block-granular streaming dataflow. Fig.~\ref{fig:streaming}(c) illustrates the resulting producer--consumer pipeline: each ready inverse block can immediately contribute to update-term generation while other blocks are still being inverted. Intermediate contributions are progressively accumulated within each block row, and the completed update terms are forwarded to the State Update FIFO for downstream consumption. This enables block-level production and block-row-level delivery without waiting for the complete inverse matrix.

For downstream execution (Fig.~\ref{fig:streaming}(b)), once a block row's update terms are available and the required recurrent state is ready, the corresponding state update and output computation can proceed concurrently with the precomputation of subsequent block rows and other chunks. This allows inter-chunk state propagation to begin earlier and reduces synchronization delays at chunk and stage boundaries. By consuming intermediate results promptly, the proposed dataflow also shortens intermediate data lifetimes, potentially reducing buffering requirements and redundant memory accesses.

To support block-granular streaming, BLoCS-GDN decomposes GDN and its variants into fine-grained DFG tasks. In precomputation, GDN, KDA and GDN2 share blockwise inversion and state-independent update-term generation but differ in key-interaction block construction. Fig.~\ref{fig:dfg} illustrates three representative precomputation examples. For GDN, scalar gate and decay factors can be factored out of the key-interaction matrix multiplication, enabling concurrent SA computation and vector-side factor generation. In contrast, KDA/GDN2 require channel-dependent operand weighting before SA matrix multiplication, introducing a longer pre-SA dependency chain and limiting computation overlap. Beyond precomputation, state-update and output computations share the same SA-based matrix-multiplication patterns, with variant-specific gate/decay handling and operand preparation.

\begin{figure}[!t]
  \centering
  \includegraphics[width=\columnwidth]{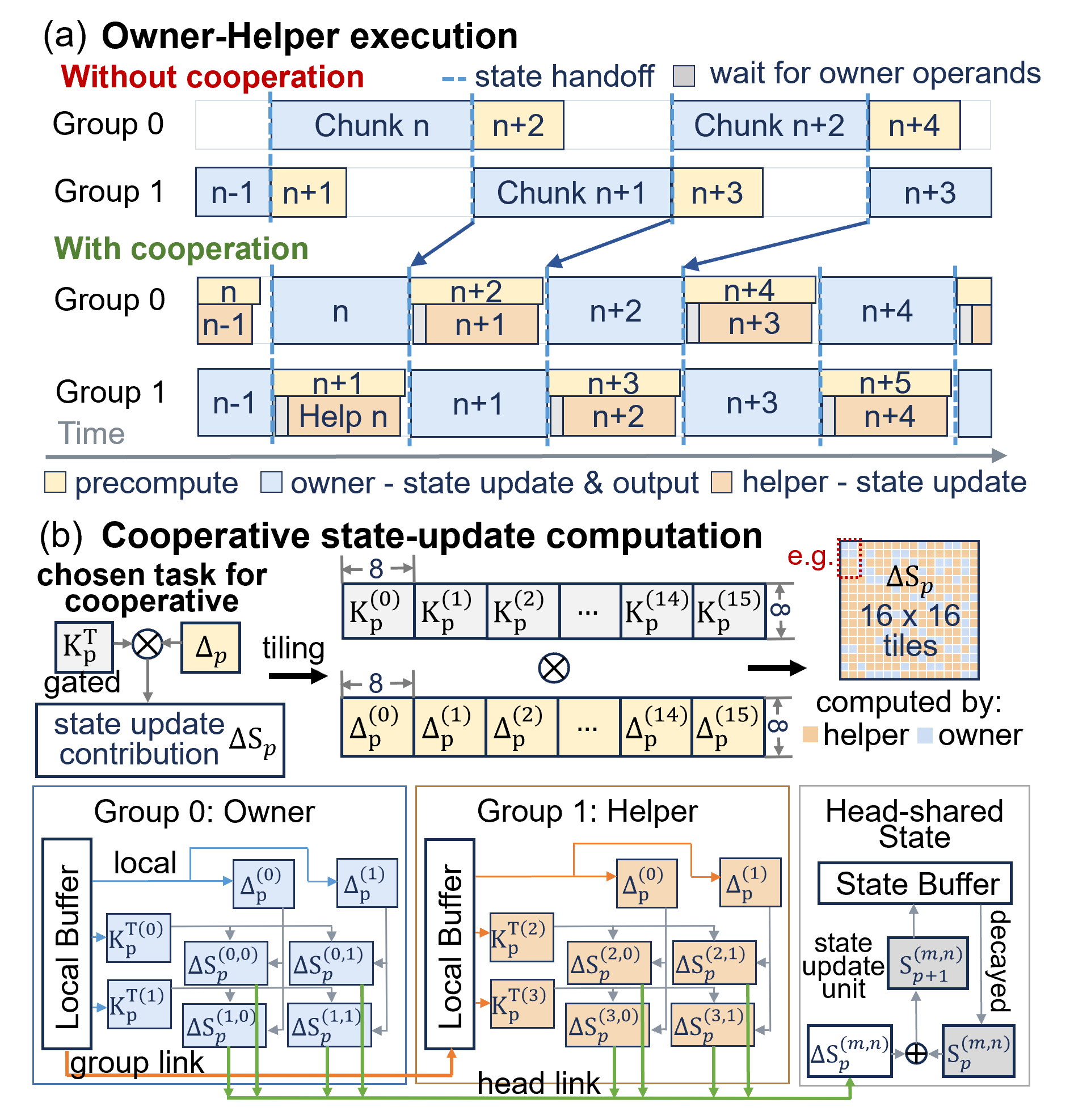}
  \vspace{-5ex}
  \caption{Owner--Helper cooperation.
    (a) Illustrative execution timelines without and with cooperation, showing earlier state handoff through cross-group assistance.
    (b) Tile-wise state-update contribution computation across Owner and Helper SAs, with centralized state updates in the head-shared unit.}
  \label{fig:cooperation}
  \vspace{-3ex}
\end{figure}

\subsection{Cooperative Multi-Group Microarchitecture}
\label{sec:cooperative_arch}

As shown in Fig.~\ref{fig:architecture}, attention heads operate independently, with each head comprising two compute groups, each equipped with 16 $8\times8$ systolic arrays (SAs), a vector unit integrating an arithmetic logic unit (ALU) and a special function unit (SFU), a partial-sum merger, and local buffers. The $8\times8$ SA dimensions align with the block granularity of the proposed dataflow, while larger matrix multiplications are further tiled into SA-sized tasks. The SAs perform BF16 matrix operations with FP32 accumulation, while auxiliary datapaths handle gating, diagonal-block inversion, and result merging. Chunks are assigned to the groups in a round-robin manner, enabling parallel precomputation and local reuse of chunk data and intermediates. The FP32 recurrent state is maintained in shared head-level storage, avoiding state migration between groups. Since state updates must progress sequentially across chunks within a head, only one chunk at a time advances the recurrent state. While its assigned group performs state-dependent computations, the other group may finish precomputing a subsequent chunk and remain idle while awaiting state handoff.

To mitigate this imbalance, BLoCS-GDN introduces an Owner--Helper cooperation mechanism, illustrated in Fig.~\ref{fig:cooperation}(a). Each chunk retains a fixed \emph{Owner} group, while the other group can act as a \emph{Helper}, using a portion of its available SAs to assist the active Owner while continuing its own precomputation. Cooperation targets the matrix-product component of recurrent-state updates, which can be decomposed into independent $8\times8$ output tiles. Since this multiplication does not directly access the previous recurrent state, cooperation requires only limited inter-group data movement. The Owner and Helper roles alternate as state propagation advances to the next chunk.

As illustrated in Fig.~\ref{fig:cooperation}(b), these state-update contribution tiles are distributed across the Owner and Helper SAs for parallel execution. The Owner transfers only the required operands to the Helper, where they are retained in local buffers for reuse. Contributions from both groups are forwarded directly to the shared head-level state-update unit, which adds each contribution to the decayed state before writeback. This organization improves compute-array utilization by distributing matrix computation while keeping recurrent-state management centralized, without state duplication or intermediate relaying through the Owner.

\subsection{DFG-Guided Offline Scheduling}
\label{sec:dfg_scheduling}

\begin{figure}[!t]
  \centering
  \includegraphics[width=\columnwidth]{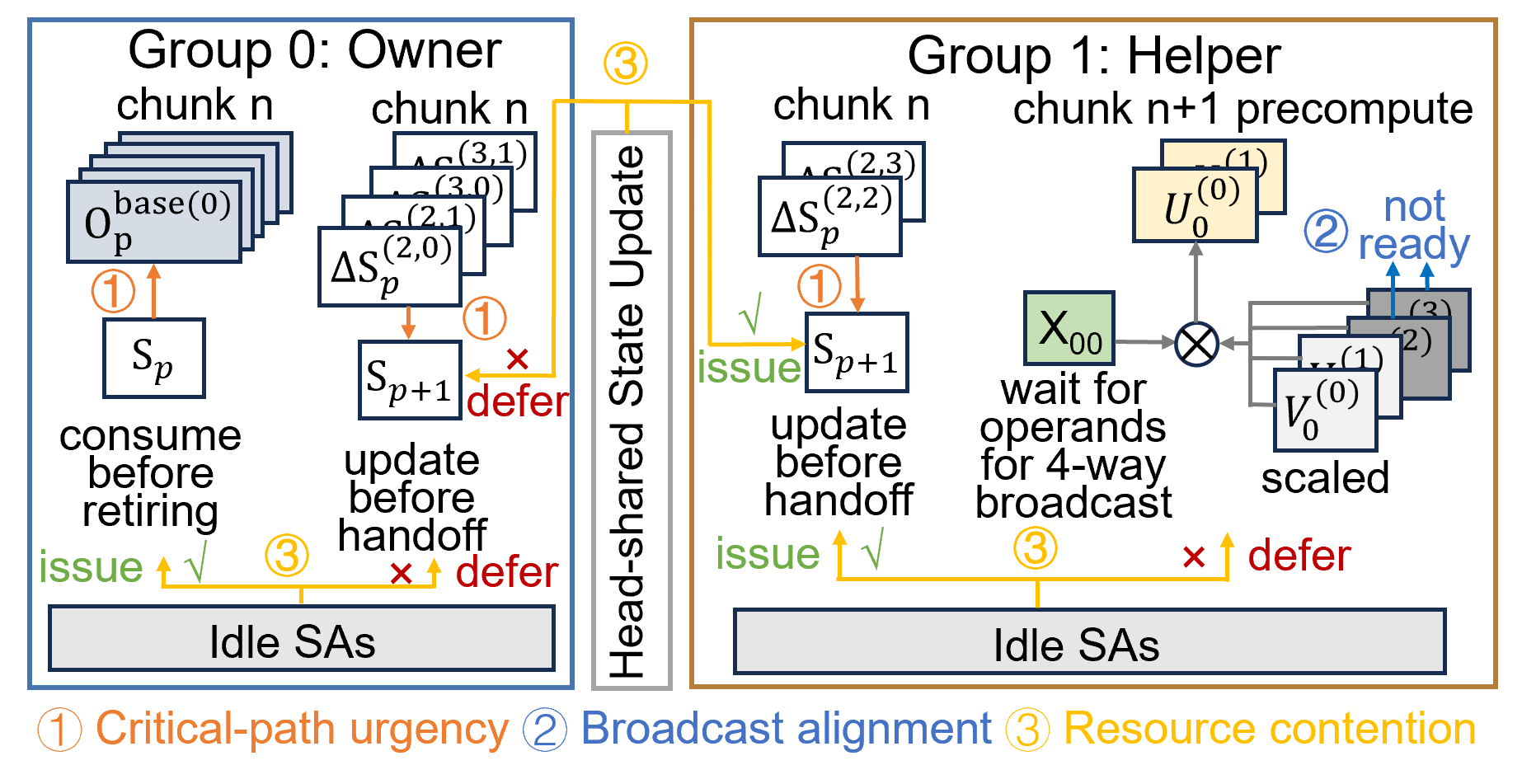}
  \vspace{-5ex}
  \caption{Resource-aware task issuance. Beyond dependency readiness, critical-path urgency, broadcast alignment, and resource contention determine whether a candidate task is issued or deferred.}
  \label{fig:scheduling}
  \vspace{-3ex}
\end{figure}

Block-granular streaming and inter-group cooperation expose abundant parallelism, yet precomputation, state updates, output computation, and cooperative tasks contend for shared SAs, memory ports, and result-delivery paths. Premature issuance of dependency-ready noncritical tasks may delay latency-critical operations, while imbalanced result production and consumption can introduce backpressure and pipeline stalls. Fig.~\ref{fig:scheduling} illustrates a resource-aware issue decision when multiple candidate tasks compete for compute resources. The Owner issues an output task to consume the required state before its release, while the Helper issues a state-update contribution to advance state handoff. Meanwhile, another Owner contribution is deferred to avoid contention at the head-shared state-update unit, and less urgent next-chunk precomputation awaits operands for coordinated broadcasting. Therefore, scheduling must coordinate task timing and resource allocation to minimize avoidable stalls and sustain computation overlap.

To this end, BLoCS-GDN employs a compiler-assisted, DFG-guided scheduling framework. Based on the decomposition in Section~III-A, the compiler constructs fine-grained DFGs of matrix and vector tasks. Subject to constraints on SAs, memory ports, on-chip interconnects, and the head-shared state-update unit, the offline scheduler jointly plans task ordering, compute-resource mapping, and issue timing. For inter-group cooperation, it assigns state-update contribution tiles to the Owner or Helper, determines their SA mapping and cooperative resource budgets, and balances current state computation against precomputation for upcoming chunks. It also coordinates the production rate of state-update contributions from both groups with the head-level commit capacity, preventing result backpressure from unnecessarily occupying SAs. For tiled matrix operations, the scheduler aligns tasks sharing common operands to exploit broadcast reuse and reduce redundant memory accesses.

The resulting plans are encoded as compact task descriptors in instruction memory, specifying task identity, compute-resource mapping, relative issue offsets, and relevant operand-sharing and inter-group transfer information. The relative issue offsets define the earliest eligible issue times with respect to each block's actual start, allowing selected noncritical tasks to be deferred to preserve resources for critical computations. At runtime, a bounded-lookahead controller considers candidates once their planned issue offsets are reached, checks the availability of required inputs and hardware resources, and arbitrates task issuance accordingly. Temporarily blocked candidates are deferred while other eligible tasks may proceed, avoiding head-of-line blocking. By moving complex resource planning offline while retaining lightweight runtime arbitration, BLoCS-GDN adapts to actual data arrival and resource contention with low scheduling overhead.

%% file: 04_Evaluation.tex
\section{EXPERIMENTAL RESULTS}
\label{sec:eval}

\subsection{Experimental Setup}
\label{sec:experimental_setup}

We evaluate GDN, KDA, and GDN2 prefill cores with 16 attention heads, $d_k=d_v=128$, and a chunk size of 64. BLoCS-GDN employs 256 KiB of on-chip storage per head. Core latency is evaluated using a cycle-accurate architectural simulator at 1 GHz. We implement BLoCS-GDN in SystemVerilog and synthesize it using Synopsys Design Compiler with the ASAP7 library~\cite{asap7}. Logic power is estimated using PrimePower with representative switching activity. SRAM area is estimated using CACTI and calibrated against published 7-nm SRAM measurements~\cite{cacti,yokoyama2020}. SRAM and LPDDR energy are calculated from memory-access statistics using the energy models in~\cite{yokoyama2023, byun2024}.

We compare against FLA, FlashQLA, and MXR on NVIDIA Jetson AGX Orin, and HA-NPU on Ascend 310P~\cite{fla,flashqla,mxr,hanpu}. GPU latency is measured using CUDA events, while energy is measured using the onboard INA3221 monitor with idle-power subtraction. Model-level evaluation uses Qwen3.5-0.8B, KDA-Sigmoid-1.3B, and Qwen3.5-0.8B-GDN2~\cite{qwen08,complex_kda,kda_sigmoid,gdn2_checkpoint} with MMLU, MMLU-Pro, and LongBench-E~\cite{mmlu,mmlu_pro,longbench}.

Our design preserves the original computation through algebraically equivalent reformulation and dependency-preserving scheduling, without introducing additional algorithmic approximation. Compared with native GPU FLA under identical inputs and gate configurations, the maximum output and final-state NMSEs are $2.86\times10^{-5}$ and $1.95\times10^{-5}$, respectively.

\subsection{Architectural Characterization}
\label{sec:architectural_characterization}

\begin{figure}[!t]
  \centering
  \includegraphics[width=\columnwidth]{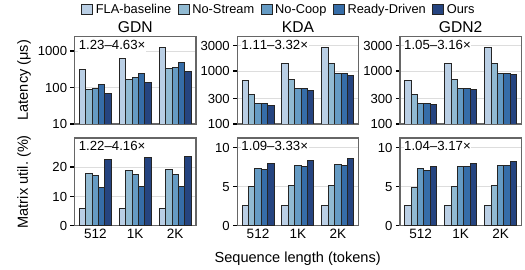}
  \vspace{-5ex}
  \caption{Ablation study on latency and matrix utilization for GDN/KDA/GDN2.}
  \label{fig:abla}
  \vspace{-3ex}
\end{figure}

\noindent\textbf{Ablation Study.} 
Fig.~\ref{fig:abla} presents the architectural ablation results for GDN, KDA, and GDN2. FLA-baseline represents a straightforward hardware mapping of the original FLA chunkwise formulation~\cite{fla,deltanet}, retaining its stage-wise execution with the same compute capacity and memory bandwidth as BLoCS-GDN. No-Stream disables block-level pipelining, No-Coop removes inter-group cooperation for state updates, and Ready-Driven replaces resource-aware scheduling with greedy task issuance.

For GDN, BLoCS-GDN achieves up to 4.63$\times$ speedup and 4.16$\times$ higher matrix utilization over FLA-baseline. No-Stream, No-Coop, and Ready-Driven all incur performance losses, with Ready-Driven exhibiting the largest slowdown, indicating the particularly significant contribution of resource-aware scheduling to GDN performance.

For KDA and GDN2, BLoCS-GDN achieves up to 3.32$\times$ and 3.16$\times$ speedups, respectively, although their matrix utilization remains substantially lower than GDN. Their more complex gating and decay operations increase vector-processing demands and fragment matrix computations, making chunk-local precomputation a more prominent performance bottleneck. Consequently, block-level streaming provides greater benefits, while inter-group cooperation and resource-aware scheduling yield more modest gains.

\begin{table}[t]
\centering
\caption{BLoCS-GDN hardware specifications and core efficiency.}
\label{tab:hardware}
\footnotesize
\renewcommand{\arraystretch}{1.12}
\setlength{\tabcolsep}{4pt}
\begin{tabular}{|l|c|}
\hline
\textbf{Metric} & \textbf{BLoCS-GDN} \\
\hline
Technology & ASAP7 (7 nm) \\
\hline
Frequency (GHz) & 1 \\
\hline
Supply Voltage (V) & 0.77 \\
\hline
Precision & BF16 / FP32 \\
\hline
On-Chip Area (mm$^2$) & 14.14 \\
\hline
\multicolumn{2}{|c|}{\scriptsize\textit{Core metrics at 2048 tokens (GDN / KDA / GDN2)}} \\
\hline
Core Throughput (Mtokens/s) & 7.649 / 2.488 / 2.367 \\
\hline
Core Energy Eff. (ktokens/J) & 229.7 / 96.4 / 92.2 \\
\hline
\end{tabular}
\vspace{-3ex}
\end{table}

\begin{figure}[!t]
  \centering
  \includegraphics[width=\columnwidth]{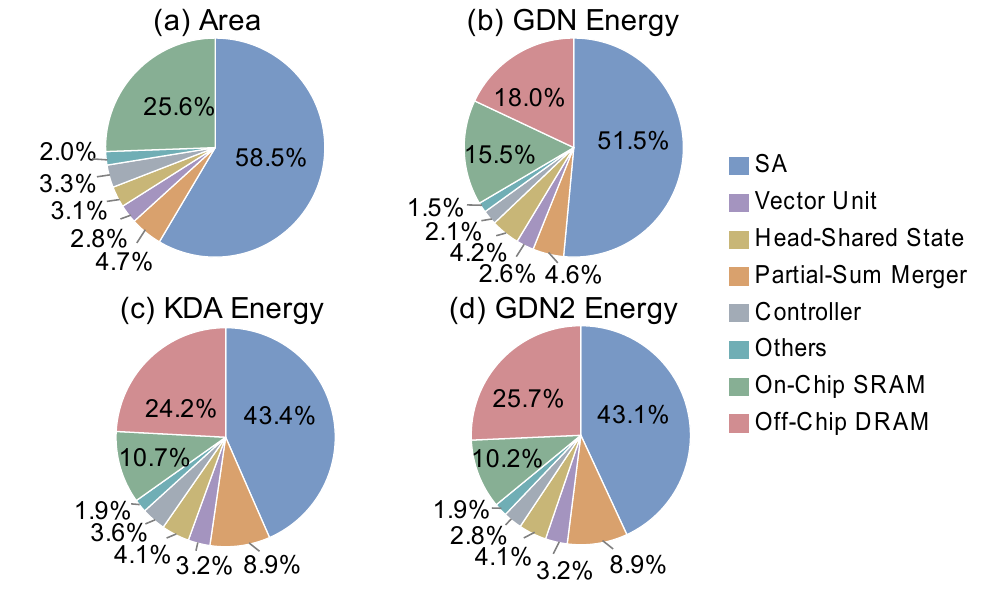}
  \vspace{-6ex}
  \caption{Breakdown of (a) area and (b)--(d) energy at 2048 tokens.}
  \label{fig:breakdown}
  \vspace{-4ex}
\end{figure}

\noindent\textbf{Hardware Cost.} 
Table~\ref{tab:hardware} summarizes the hardware specifications and core efficiency of BLoCS-GDN, while Fig.~\ref{fig:breakdown} presents the area and energy breakdowns. 
SRAM energy is estimated using measured 7-nm read/write energies of 0.053/0.092 pJ/bit/access, scaled to the operating voltage~\cite{yokoyama2023}. LPDDR energy is modeled at 4.48 pJ/bit~\cite{byun2024}.

The area breakdown shows that fine-grained scheduling and inter-group cooperation incur modest control overhead. Compared with GDN, KDA and GDN2 exhibit higher relative energy contributions from auxiliary computation and memory accesses, consistent with their greater non-matrix processing demands and lower matrix utilization.

\begin{figure}[!t]
  \centering
  \includegraphics[width=0.9\columnwidth]{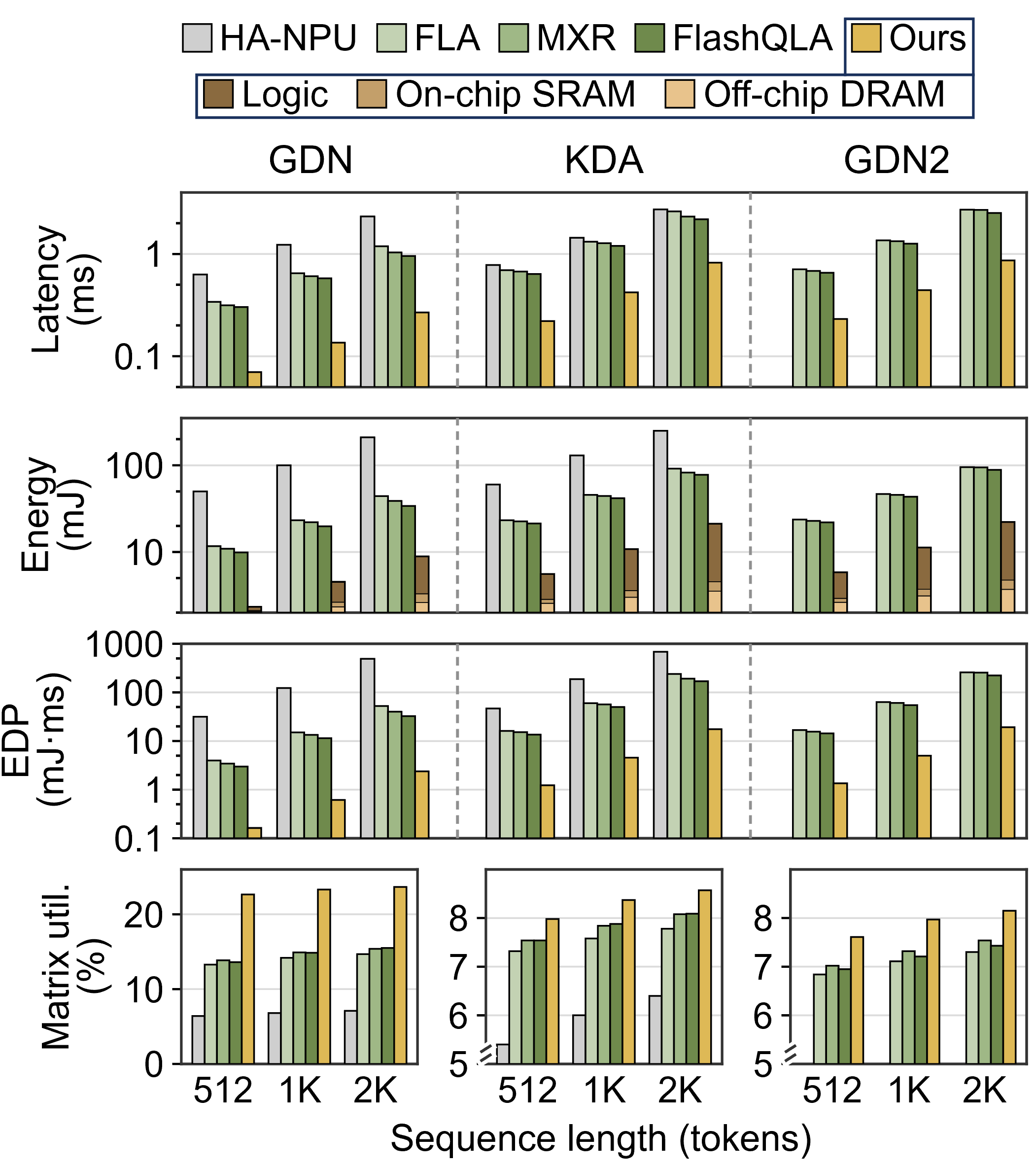}
  \vspace{-2ex}
  \caption{Core-level comparison with HA-NPU (Ascend 310P) and FLA, MXR, and FlashQLA (Jetson AGX Orin) in latency, energy, EDP, and matrix utilization. HA-NPU results are available for GDN and KDA only.}
  \label{fig:core_comparison}
  \vspace{-3ex}
\end{figure}

\begin{figure}[!t]
  \centering
  \includegraphics[width=0.9\columnwidth]{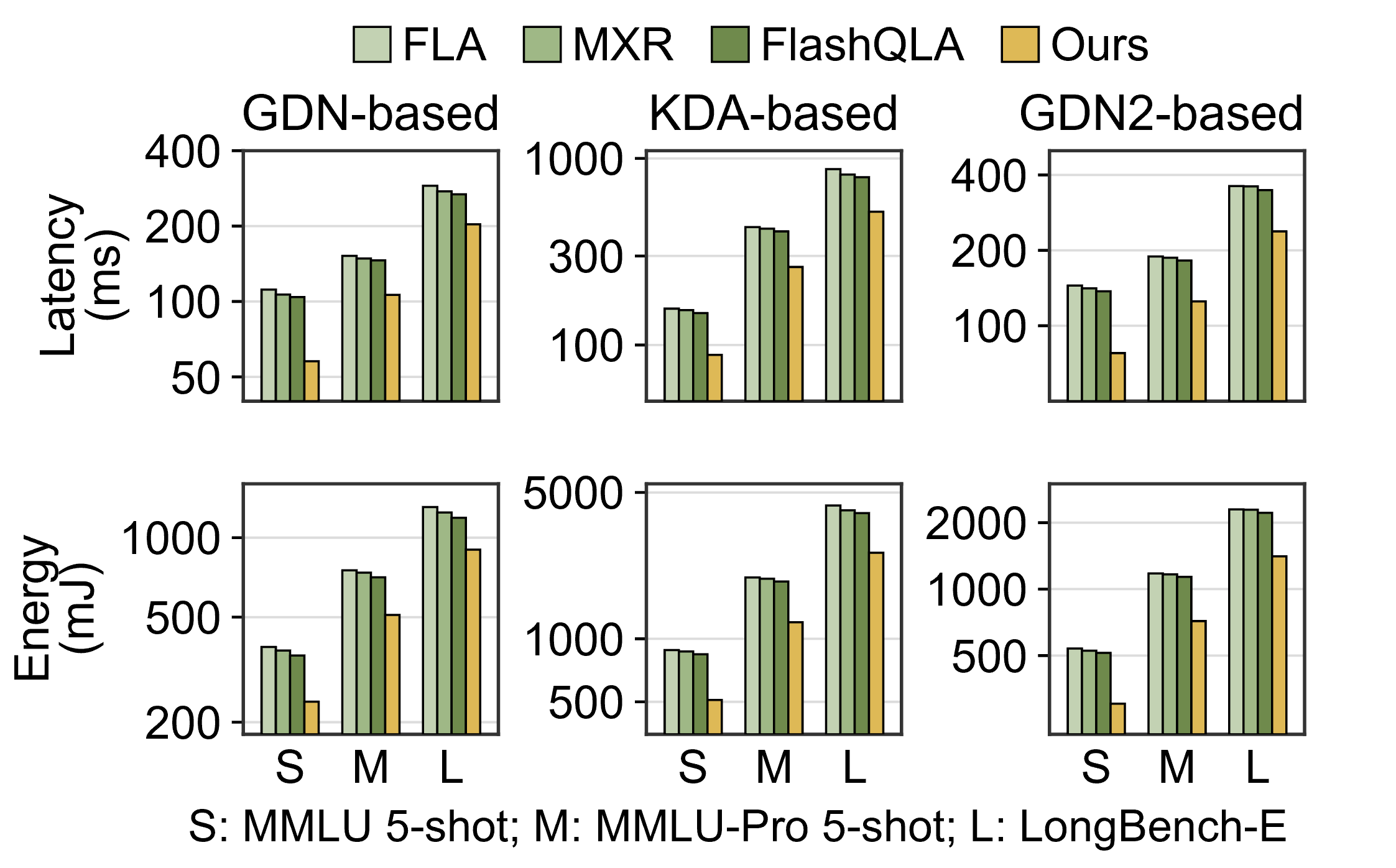}
  \vspace{-2ex}
  \caption{Model-level latency and energy under short (S), medium (M), and long (L) context workloads.}
  \label{fig:e2e_comparison}
  \vspace{-4ex}
\end{figure}

\subsection{Performance Comparison}
\label{sec:performance_comparison}

\noindent\textbf{Core Level.} Fig.~\ref{fig:core_comparison} compares BLoCS-GDN against FLA and FlashQLA and MXR on NVIDIA Jetson AGX Orin, as well as HA-NPU on Ascend 310P. Across GDN, KDA, and GDN2 with varying sequence lengths, BLoCS-GDN consistently achieves lower core latency, energy consumption, and energy-delay product (EDP), along with higher matrix utilization. 
For GDN, BLoCS-GDN delivers up to 4.33$\times$ core speedup and 18.59$\times$ EDP improvement over the leading GPU baseline FlashQLA, and up to 9.05$\times$ speedup and 204.96$\times$ EDP improvement over HA-NPU, with matrix utilization reaching 23.66\%. For KDA and GDN2, the respective speedups over FlashQLA reach 2.88$\times$ and 2.91$\times$, with EDP improvements of up to 11.01$\times$ and 11.61$\times$.

\noindent\textbf{Model Level.} Furthermore, we evaluate model-level prefill performance for GDN, KDA, and GDN2 using Qwen3.5-0.8B, KDA-Sigmoid-1.3B, and Qwen3.5-0.8B-GDN2, respectively. We combine GPU-profiled execution with the corresponding BLoCS-GDN core latency and energy estimates. As shown in Fig.~\ref{fig:e2e_comparison}, short-, medium-, and long-context workloads are drawn from MMLU and MMLU-Pro in 5-shot settings and LongBench-E~\cite{mmlu,mmlu_pro,longbench}, covering approximately 0.3--0.9K, 1.5--2.0K, and 3.1--4.1K input token lengths, respectively. Compared with FlashQLA, BLoCS-GDN achieves 1.32--1.80$\times$ speedup and 1.32--1.70$\times$ energy reduction, demonstrating that core-level optimizations translate into meaningful model-level benefits.

%% file: 05_Conclusion.tex
\section{Conclusion}

This paper presents BLoCS-GDN, an efficient ASIC accelerator for GDN and its variants. By integrating block-granular streaming dataflow, cooperative multi-group execution, and DFG-guided offline scheduling, BLoCS-GDN improves computation overlap and hardware resource utilization. Experimental results demonstrate up to 4.33$\times$ core speedup across GDN, KDA, and GDN2, along with up to 1.80$\times$ model-level speedup.